\documentclass[10pt,conference]{IEEEtran}

\usepackage{amsmath}
\usepackage{booktabs}
\usepackage{cite}
\usepackage{graphicx}
\usepackage{url}

\title{Which Function First? Evaluating Code LLMs for Pre-Confirmation Security Review Prioritisation}

\author{
\IEEEauthorblockN{Radowanul Haque}
\IEEEauthorblockA{
School of Computing\\
Ulster University\\
Belfast, UK\\
haque-r1@ulster.ac.uk}
\and
\IEEEauthorblockN{Aftab Ali}
\IEEEauthorblockA{
School of Computing\\
Ulster University\\
Belfast, UK\\
a.ali@ulster.ac.uk}
\and
\IEEEauthorblockN{Sally McClean}
\IEEEauthorblockA{
School of Computing\\
Ulster University\\
Belfast, UK\\
si.mcclean@ulster.ac.uk}
\and
\IEEEauthorblockN{Naveed Khan}
\IEEEauthorblockA{
School of Computing\\
Ulster University\\
Belfast, UK\\
n.khan@ulster.ac.uk}
}

\begin{document}

\maketitle

\begin{abstract}
Code LLMs can identify potential source-code vulnerabilities,
but this does not answer a practical security-review question:
\emph{which unconfirmed function should be inspected first?}
Unlike vulnerability recognition, review urgency also depends
on attacker reachability, access constraints, and potential
consequences. We investigate whether independent code-LLM
judgements can induce urgency-sensitive review queues from
code and operational context available before vulnerability
confirmation. We construct 120 technically validated
vulnerable--patched C pairs with provisional, AI-assisted
urgency grades, and evaluate four code LLMs under Code-only
and Code+Context conditions alongside random and Flawfinder
baselines. Claude places vulnerable variants in all 24 initial
Code-only review positions at a 10\% budget. Yet, in
a separate retrospective ranking of the 120
known-vulnerable functions, its tie-averaged urgency
NDCG@10\% is 0.320, against a random expectation
of 0.388. Conditional
urgency-permutation tests find no statistically significant
positive urgency alignment after correction for multiple
comparisons. Context effects are model-dependent and
statistically uncertain, while tied scores further affect early
ordering. These preliminary findings motivate ranking-native
LLM methods and independent validation of review-urgency
judgements.
\end{abstract}

\section{Introduction}

Code LLMs are increasingly investigated for detecting security weaknesses in source code~\cite{zhou2025llmreview,ullah2024secllmholmes}. However, identifying a potentially vulnerable function does not necessarily establish which function deserves earlier security review. Secure code review remains an important means of identifying weaknesses before they become confirmed vulnerabilities, yet empirical evidence shows that security concerns are not always resolved during review~\cite{charoenwet2024securecode}. When many functions compete for limited analyst attention, the practical question is therefore not only whether a function may be vulnerable, but \emph{which unconfirmed function should be inspected first?} Consider two functions containing similar unsafe memory operations. One processes unauthenticated network input in a shared service, while the other handles an administrator-controlled local file. Although both may contain security weaknesses, their review urgency can differ because of attacker reachability, access constraints, and potential consequences. Supporting this decision could extend Code LLMs from isolated security assessments towards allocating review attention where it is most needed.

Existing code-analysis research primarily investigates vulnerability recognition and localisation. Devign and ReVeal study function-level detection, while LineVul additionally identifies vulnerable lines~\cite{zhou2019devign,chakraborty2022reveal,fu2022linevul}. Big-Vul and PrimeVul provide benchmarks for evaluating vulnerability detection using retrospectively labelled source code~\cite{fan2020bigvul,ding2025primevul}. Recent reviews examine LLM-based detection and repair~\cite{zhou2025llmreview}, while SecLLMHolmes reports limitations in the reliability of LLM security judgements~\cite{ullah2024secllmholmes}. These approaches help identify potentially vulnerable code, but their evaluation generally focuses on individual predictions rather than the relative urgency of inspecting different functions. Although prediction scores can be sorted into a queue, a high vulnerability score need not correspond to greater review urgency when operational circumstances differ.

Prioritisation itself is well established in software security. Earlier research has investigated the limitations of static-analysis warning priorities~\cite{kim2007warnings}, while more recent work studies source-code prioritisation using trustworthiness metrics~\cite{medeiros2023trustworthiness} and static-analysis evidence~\cite{charoenwet2024sast}. Vulnerability management frameworks such as CVSS and EPSS support decisions about identified vulnerabilities using severity and exploitation likelihood~\cite{first2023cvss,jacobs2021epss}. Data-driven vulnerability prioritisation has also been extensively studied~\cite{le2023survey}. FVulPri ranks functions identified as vulnerable~\cite{wang2025fvulpri}; LLM-based SSVC triage considers known vulnerabilities~\cite{alhaddad2025prompting}, and Ni et al.~\cite{ni2026triage} prioritise reports produced by program analysis. More closely, Antaeus~\cite{armillotta2026antaeus} uses heuristic filtering and agentic LLM ranking to select repository functions for subsequent automated vulnerability analysis. Its prioritisation supports vulnerability discovery, rather than evaluating the relative urgency of human inspection. Our focus is therefore not function ranking itself, but whether Code LLMs can support an \emph{urgency-sensitive review decision} before vulnerability confirmation.

\begin{figure}[t]
    \centering
    \includegraphics[width=\columnwidth]{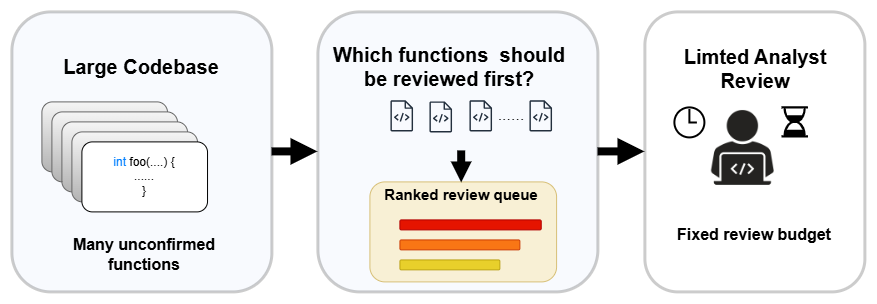}
    \caption{LLM-based pre-confirmation security review prioritisation. Models use source code and neutral operational evidence, not vulnerability-confirmation metadata.}
    \label{fig:method}
\end{figure}

We formulate this problem as \emph{LLM-based pre-confirmation security review prioritisation}. The decision unit is a source-code function whose vulnerability status remains unconfirmed. Given limited review capacity, the objective is to order functions according to their expected security-review value. In addition to source code, models may receive operational information about input origin, authentication, privileges, reachability, execution environment, and affected resources. Such factors are relevant to context-sensitive security decisions~\cite{jung2022cavp}, but our setting differs from post-disclosure vulnerability management because confirmed CWE labels, CVE/CVSS information, advisories, exploit reports, patch identity, and validation evidence are unavailable to the model (Fig.~\ref{fig:method}). Success is assessed through the quality of the resulting review queue rather than individual vulnerability predictions alone.

Existing vulnerability benchmarks provide retrospectively labelled defects and patches but lack systematic, prospective function-level urgency judgements and operational context~\cite{fan2020bigvul,ding2025primevul}. We therefore construct 120 controlled vulnerable--patched C pairs across ten CWE families with six operational fields and provisional urgency grades. Compilation, sanitisers, and behavioural oracles validate the designed defects and their removal; an AI-assisted rubric assigns urgency separately, without practitioner validation. This distinction enables an initial test of urgency-sensitive ordering without conflating defect correctness with urgency validity.

We ask whether Code-only assessments induce useful queues (\emph{RQ1}), whether operational context changes their quality (\emph{RQ2}), and whether priorities respond to vulnerability-removing patches with context fixed (\emph{RQ3}). These tests probe the suitability of pointwise judgements for urgency-sensitive ordering.

\textbf{Contributions.} First, we formulate and investigate pre-confirmation function-level security review as an urgency-sensitive, budgeted ranking problem with an explicit information boundary. Second, we develop a technically validated, controlled benchmark combining vulnerable-patched pairs with operational context and provisional urgency labels. Third, we present preliminary evidence on the relationship between vulnerability recognition, priority assignment, and review-queue quality, supported by contextual, patch-sensitivity, tie-breaking, urgency-randomisation, and static-analysis diagnostics.

\section{Formulating LLM Review Prioritisation}
Let $F=\{f_1,\ldots,f_n\}$ be unconfirmed candidate functions and $B<n$ a review budget measured in functions. An analyst inspects the first $B$ items of ordering $\pi$. A long-term objective is
\begin{equation}
\pi^*=\arg\max_{\pi}\sum_{j=1}^{B}w_j\,u(f_{\pi_j}),
\label{eq:objective}
\end{equation}
where $w_j$ discounts lower positions and $u(f)$ is expected security-review value, incorporating defect likelihood, attacker access, and consequence rather than vulnerability likelihood alone. Variable review costs are future work.

Models independently assign \textsc{Safe}, \textsc{Low}, \textsc{Medium}, or \textsc{High} and confidence $c(f)\in[0,1]$. \textsc{Safe} means no identified review-worthy defect, not guaranteed absence. With tiers $r(f)\in\{0,1,2,3\}$, we rank by $s(f)=r(f)+0.01c(f)$, so confidence never overrides a higher tier. Original shuffled inference order breaks exact ties; random tie-breaking is also assessed. This is a pointwise-induced queue, not pairwise/listwise optimisation of Eq.~\ref{eq:objective}. Coarse tiers and ties motivate ranking-native methods.

\section{Controlled Feasibility Study}

\subsection{Synthetic Benchmark}

We constructed 120 synthetic vulnerable--patched C pairs across ten
CWE families (12 per family): CWE-22, CWE-78, CWE-125, CWE-134,
CWE-190, CWE-401, CWE-415, CWE-416, CWE-476, and CWE-787.
GPT-5.6 Sol, used through Codex in Ultra mode, assisted construction
and later generated the provisional annotations; it was not evaluated.
Generation was priority-blind, with no target grades, distributions,
or priority-specific templates. Each patch changes one to four lines
while preserving benign behaviour. Both variants compile under C11
with GCC 11.4.0. Applicable sanitisers or behavioural oracles
reproduce the designed trigger, verify its removal, and exercise
benign or boundary cases on both variants. Invalid fixes, regressions,
and duplicates are rejected. During duplicate screening, the maximum
retained 5-gram Jaccard similarity was 0.805, below the 0.82
rejection threshold. These checks establish designed-defect
correctness, not urgency. The mixed queue contains functions with and without the designed
defect, while matched variants hold the operational scenario fixed
for RQ3. This isolates responses to a small vulnerability-removing
edit from responses to different deployment conditions. The balanced
pool supports controlled comparison and does not estimate
vulnerability prevalence in production repositories. After technical validation, the same fixed prompt and written rubric
were applied to all 120 vulnerable functions using their code and
six neutral context fields: input origin, authentication, required
privilege, reachability, execution environment, and affected resource.
GPT-5.6 Sol returned a priority, confidence score, and justification.
\textsc{Low} denotes constrained cases; \textsc{Medium} denotes
plausible attacker influence moderated by barriers; and \textsc{High}
denotes readily reachable influence or sensitive consequences.
The resulting distribution is 45 \textsc{Low}, 61 \textsc{Medium},
and 14 \textsc{High}. Patched variants receive \textsc{Safe} only
when validation confirms removal of the designed defect.
The AI-generated annotations were not manually reviewed, modified,
independently replicated, or adjudicated; they are therefore
provisional construct labels rather than practitioner-validated
ground truth. Model and annotation inputs exclude CWE labels,
pair identifiers, reference grades, patch status, triggers,
and validation evidence. The anonymised benchmark dataset is available at \url{https://shorturl.at/33oQ3}.

\subsection{Models and Evaluation}

We evaluate Qwen3-Coder-Next~\cite{qwen2026codernext}, Devstral-Small-2~\cite{mistral2025devstralsmall2}, KAT-Coder-V2.5-Dev~\cite{kwaipilot2026katdev}, and Claude Sonnet 4.6~\cite{anthropic2026sonnet46} without fine-tuning. The 240 variants are independently evaluated in the same seed-42 shuffled order, without pair identities. Code-only receives the target C function with occasional helpers or a \texttt{main()} harness; Code+Context adds six neutral fields. Variants within each pair share context. Instructions, priorities, JSON schema, and temperature-zero decoding are held constant; models receive no reference grades or pair status. Across 240 candidates, we report NDCG@10\%, full NDCG, Recall@10\%, and secondary Macro-F1, with relevance \textsc{Safe}=0 through \textsc{High}=3, gains $2^r-1$, and logarithmic discount. Random-order expectations use exact computation and a 100,000-permutation NDCG@10\% reference range $[0.111,0.388]$. Context deltas have 95\% percentile CIs from 20,000 pair-cluster bootstrap resamples. We assess ties with 10,000 random resolutions using shared item keys across conditions; tie intervals are not sampling CIs. An oracle-filtered vulnerable-only 12-of-120 ranking is an offline diagnostic, not a deployable workflow. To isolate urgency from vulnerability recognition without changing the 240-function pool, we also compute an oracle reference with all vulnerable functions first but randomly ordered urgency grades. For each model-condition queue, 20,000 conditional permutations shuffle reference urgency grades only among vulnerable functions, preserving predicted scores and vulnerability status. These tests average exact score ties, use one-sided tests for positive urgency alignment, and apply Holm correction across eight model-condition comparisons. Flawfinder~\cite{wheelerflawfinder} provides a context-free reference: maximum native alert risk per file, ranked with 10,000 random tie-breaks. This is a file-level proxy, not a function-level urgency predictor. Pair membership is restored only for RQ3.

\begin{table*}[t]
\caption{Review-queue results (LLMs: fixed tie order; Flawfinder: mean over 10,000 tie-breaks). $\Delta$: context effects with 95\% pair-bootstrap CIs. V$>$P/T/P$>$V: pair directions.}
\label{tab:results}
\centering
\scriptsize
\setlength{\tabcolsep}{2.8pt}
\begin{tabular}{@{}llrrrrl@{}}
\toprule
Model & Input & NDCG@10\% & NDCG & Recall@10\% & Macro-F1 & V$>$P/T/P$>$V \\
\midrule
Random baseline & -- & 0.233 & 0.674 & 10.0\% & -- & -- \\
Flawfinder & file risk & 0.211 & 0.665 & 11.1\% & -- & 8/111/1 \\
\midrule
Qwen3-Coder-Next & C & 0.252 & 0.684 & 12.5\% & 0.156 & 39/64/17 \\
& C+Ctx & 0.318 & 0.715 & 14.2\% & 0.181 & 46/68/6 \\
& $\Delta$ [95\% CI] & +0.065 [-0.043, 0.202] & +0.031 [-0.014, 0.072] & +1.67 pp [-2.50, 6.67] & -- & -- \\
\addlinespace
Devstral-Small-2 & C & 0.313 & 0.712 & 12.5\% & 0.171 & 24/94/2 \\
& C+Ctx & 0.378 & 0.727 & 13.3\% & 0.185 & 23/91/6 \\
& $\Delta$ [95\% CI] & +0.065 [-0.086, 0.201] & +0.015 [-0.022, 0.057] & +0.83 pp [-4.17, 4.17] & -- & -- \\
\addlinespace
KAT-Coder-V2.5 & C & 0.356 & 0.732 & 15.0\% & 0.283 & 56/63/1 \\
& C+Ctx & 0.345 & 0.729 & 14.2\% & 0.293 & 65/51/4 \\
& $\Delta$ [95\% CI] & -0.011 [-0.153, 0.123] & -0.003 [-0.061, 0.046] & -0.83 pp [-4.17, 3.33] & -- & -- \\
\addlinespace
Claude Sonnet 4.6 & C & 0.397 & 0.766 & 20.0\% & 0.334 & 100/19/1 \\
& C+Ctx & 0.473 & 0.792 & 20.0\% & 0.292 & 108/12/0 \\
& $\Delta$ [95\% CI] & +0.077 [-0.030, 0.159] & +0.026 [-0.0002, 0.046] & +0.00 pp [0.00, 0.83] & -- & -- \\
\bottomrule
\end{tabular}
\end{table*}

\section{Emerging Results}

\subsection{RQ1 Code-Only Prioritisation}
All Code-only NDCG@10\% point estimates (0.252--0.397) exceed the random expectation (0.233), while Flawfinder scores 0.211 (Table~\ref{tab:results}). Recall@10\% ranges from 12.5\% to 20.0\%. Claude reaches the theoretical 20\% recall ceiling (24 of 120 vulnerable functions), but its early NDCG of 0.397 only narrowly exceeds the random-permutation upper reference of 0.388. This reference is not a confidence interval, and fixed score ties limit inference.

\subsection{RQ2 Effect of Pre-Confirmation Context}
Context changes early NDCG by +0.066 (Qwen), +0.065 (Devstral), -0.011 (KAT), and +0.076 (Claude), but all paired-bootstrap CIs include zero. Claude's Macro-F1 falls from 0.334 to 0.292 as NDCG@10\% rises from 0.397 to 0.473; KAT shows the opposite direction. Thus classification and queue quality need not improve together.

\begin{figure}[t]
    \centering
    \includegraphics[width=\columnwidth]{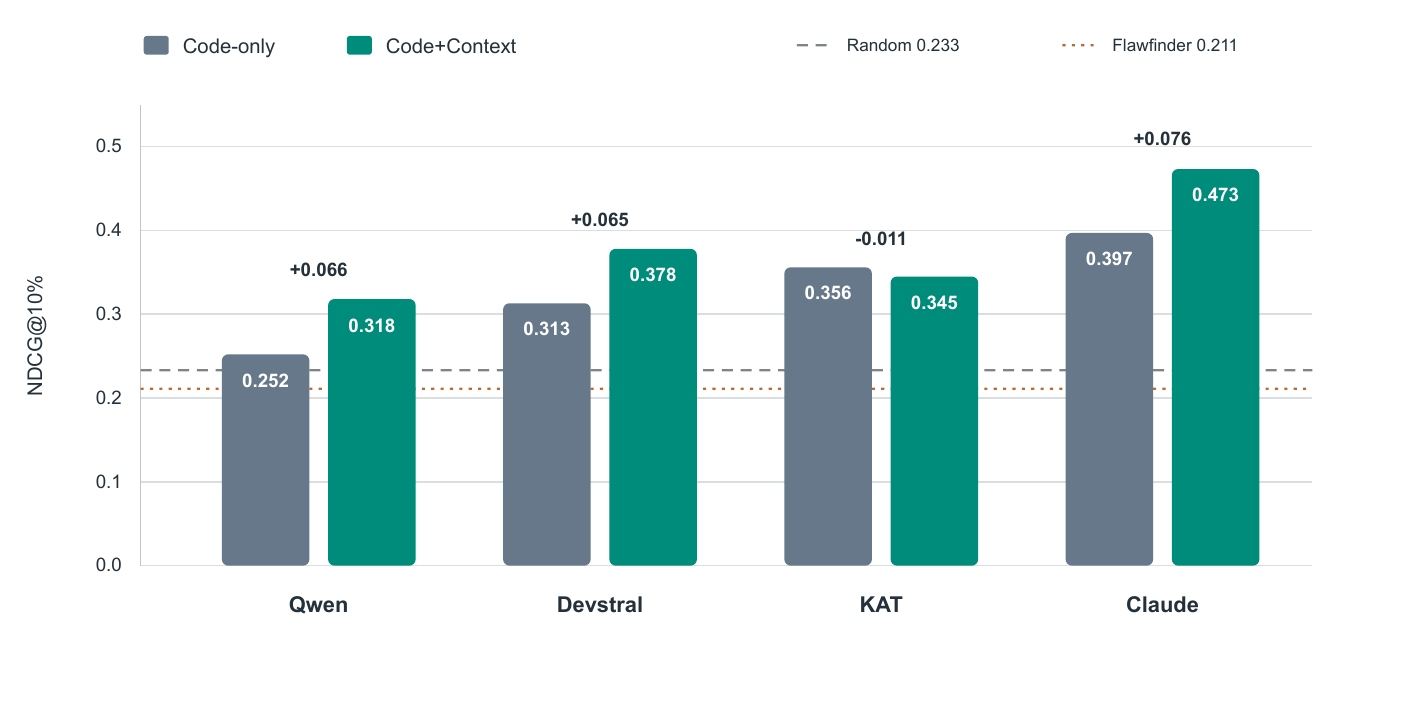}
    \caption{Early NDCG@10\% (LLM fixed tie order); references: random expectation and context-free Flawfinder tie mean.}
    \label{fig:context}
\end{figure}

\subsection{RQ3 Patch Sensitivity}
With context fixed, Claude gives vulnerable variants higher tiers in 100/120 code-only and 108/120 contextual pairs, with zero contextual reversals. Qwen yields 39/64/17 and 46/68/6 vulnerable-higher/tie/patched-higher pairs; Devstral 24/94/2 and 23/91/6; KAT 56/63/1 and 65/51/4. These ordinal comparisons show model-dependent patch sensitivity, not broader risk reduction.

\subsection{Additional Ranking Diagnostics}
Flawfinder achieves 0.211 early NDCG (random 0.233), 0.317 vulnerable-only NDCG (random 0.388), and patch directions 8/111/1. Its 95\% tie-sensitivity range is $[0.124,0.312]$. The highest-risk group contains 29 \textsc{Safe} functions but only one \textsc{High}, suggesting limited alignment with provisional urgency. This file-risk comparison is descriptive, not a general SAST evaluation. Random tie resolution yields substantial early-NDCG variation, particularly KAT Code-only $[0.226,0.446]$. On 120 oracle-filtered vulnerable functions, contextual NDCG@10\% ranges from 0.351 (KAT) to 0.502 (Devstral), with Claude at 0.428. The random expectation is 0.388 for this pool, versus 0.233 for the mixed queue, so their scores are not directly comparable. In the original mixed queue, perfect vulnerability separation followed by random urgency ordering gives expected NDCG@10\% of 0.466. Conditional urgency permutations preserve each model's vulnerability recognition: Claude Code+Context scores 0.476 with ties averaged, versus conditional expectation 0.462 ($p=0.383$). Devstral Code+Context scores 0.390 versus 0.305 (nominal $p=0.049$, Holm-adjusted $p=0.394$). None of the eight model-condition comparisons shows positive urgency alignment after Holm correction. These retrospective references use hidden labels only for evaluation; the main table reports fixed-order LLM scores rather than tie-averaged values.

\section{Discussion}
Our most revealing result is the separation between vulnerability recognition and urgency ordering. Claude's Code-only queue fills all 24 early positions with vulnerable variants, reaching the maximum possible Recall@10\%, but its oracle-filtered vulnerable-only urgency NDCG@10\% is 0.320, below the random expectation of 0.388. More directly, a hypothetical oracle that perfectly separates vulnerable from patched functions but randomises urgency still achieves mixed-queue NDCG@10\% of 0.466. The conditional permutation tests provide no Holm-corrected evidence of further urgency discrimination by the evaluated LLMs. These observations are not evidence of equivalence to random ordering, but show that vulnerability recognition can explain much of a promising review-queue score. Moreover, KAT's Macro-F1 rises with context as its early NDCG falls, whereas Claude shows the reverse; context gains remain uncertain under paired bootstrap intervals. This motivates evaluating urgency ordering directly rather than inferring it from pointwise detection or classification. The reference priorities remain provisional, so these metrics measure alignment with the benchmark rubric, not demonstrated analyst benefit.

The Flawfinder comparison is limited: its maximum file-level risk may reflect helpers or test harnesses, while LLMs assess a designated function. It lacks operational context, produces more ties, and is not a matched function-level SAST benchmark. We make no general claim that LLMs outperform SAST. Simple context-aware heuristics remain important future comparators.

\subsection{Threats to Validity}
The principal construct threat is that urgency grades are assigned through an AI-assisted rubric without independent human annotation, inter-rater agreement, or adjudication. Their agreement with predictions cannot establish practitioner-valued urgency. The balanced synthetic C benchmark covers ten CWE families rather than naturally imbalanced repository queues, limiting external validity; patched functions are \textsc{Safe} only with respect to the designed defects. The vulnerable-only and conditional permutation diagnostics use ground-truth status unavailable at deployment, while urgency permutations assume exchangeability of the provisional grades among vulnerable functions. Exact-score ties and coarse risk levels make early ordering sensitive to tie resolution. Test harnesses and helper code may influence both model assessments and file-level Flawfinder warnings. A single generation pipeline, one matched prompt, and one temperature-zero response per condition further limit generalisation.

\section{Future Plans}

Our immediate priority is to establish whether the proposed
review-urgency criteria can be applied consistently. We plan
a blinded annotation pilot covering all ten CWE families,
initially targeting 30 vulnerable-patched pairs and three
security practitioners. Participants will assess functions
using source code and operational context without access to
reference labels or model predictions. We will examine
inter-rater agreement and disagreements to refine the rubric.
If agreement remains low, we will reconsider the urgency
construct before expanding the benchmark. Building on these findings, we plan to investigate lightweight
pairwise LLM re-ranking of shortlisted functions, comparing
it with pointwise ordering and simple context-aware heuristics
using ranking effectiveness and inference cost. Subsequently,
we will examine selected open-source repository snapshots,
documenting which pre-confirmation contextual information
can be reliably established. This staged approach will help
determine whether ranking-native methods provide practical
benefits and whether the proposed priorities generalise
beyond controlled scenarios.
\section{Conclusion}
We formulate pre-confirmation security-review prioritisation as a budgeted, urgency-sensitive ordering problem distinct from vulnerability recognition. Preliminary evidence across four code LLMs shows that recognising vulnerable code need not establish urgency ordering. Practitioner-grounded labels and ranking-native methods are the next steps.

\section*{Acknowledgements}
This research is supported by the PwC Advanced Research Engineering
Centre (ARC), funded by Invest NI and part-financed by the European
Regional Development Fund (2014--2020).
\clearpage
\bibliographystyle{IEEEtran}
\bibliography{references}

\end{document}